\documentclass[
 reprint,
 amsmath,amssymb,
 aps,
 pra,
 showkeys,
]{revtex4-2}

\usepackage{graphicx}
\usepackage{dcolumn}
\usepackage{bm}

\usepackage{etoolbox}
\usepackage{xcolor}
\usepackage{tikz}
\usetikzlibrary{arrows.meta,positioning,fit}

\makeatletter
\patchcmd{\@bibdataout@aps}{author="08"}{author="48"}{}{}
\patchcmd{\@bibdataout@aps}{author="08"}{author="48"}{}{}

\def\frontmatter@abstractheading{
 \begingroup
  \centering\large\bfseries
  \abstractname
  \par
 \endgroup
}
\makeatother

\makeatletter
\def\fps@figure{!t}
\makeatother

\newcommand{\ii}{\mathrm{i}}
\newcommand{\id}{\mathbb{I}}

\tikzset{
  paper/.style={font=\rmfamily\small,text=black,>=Latex,line cap=round},
  anc/.style={circle,draw=black,fill=white,minimum size=7.6mm,inner sep=0pt,line width=.75pt},
  tgt/.style={circle,draw=black,fill=black!12,minimum size=7.6mm,inner sep=0pt,line width=.85pt},
  edge/.style={draw=black,line width=.85pt},
  local/.style={-{Latex[length=2.1mm,width=1.45mm]},draw=black,densely dashed,line width=.75pt,shorten <=1.5pt,shorten >=1.5pt},
  flowarrow/.style={-{Latex[length=2.1mm,width=1.45mm]},draw=black!85,line width=.75pt},
  heading/.style={font=\rmfamily\small\bfseries,text=black,anchor=west},
  hint/.style={font=\rmfamily\footnotesize,align=center,text=black},
  formula/.style={align=center,text=black,inner sep=3pt},
  labbox/.style={draw=black!50,line width=.5pt},
  labname/.style={font=\rmfamily\footnotesize,text=black},
  gatebox/.style={draw=black!90,fill=white,line width=.5pt,font=\footnotesize,inner sep=2.2pt,minimum height=4.6mm},
  cc/.style={draw=black,double,double distance=1.1pt,line width=.4pt,-{Latex[length=1.9mm,width=1.4mm]}},
  ccpath/.style={draw=black,double,double distance=1.1pt,line width=.4pt}
}

\begin{document}

\title{Enhancing the Versatility of Controlled Remote Operations on Qudits with a Single Sender and Multiple Receivers}
\author{Yi Zhao}
\author{Sougato Bose}
\email[Contact author: ]{s.bose@ucl.ac.uk}
\affiliation{Department of Physics and Astronomy, University College London, Gower Street, London WC1E 6BT, United Kingdom}

\date{\today}
\begin{abstract}
The existing graph-state controlled remote implementation of operations (CRIO) protocol enables local operations to be projected onto distant systems through stators. A stator is a state-operator object which links the receiver-side encoding and the sender-side operation through an eigenoperator relation. We examine the protocol for the qudit case of dimension \(d\). We also extend it to a single-sender, multi-receiver controlled remote joint operation protocol. In our qudit construction, both the stator form and the sender-side generalised Pauli-\(X\) operator are fixed. We show that the resulting stator eigenoperator relation holds for any unitary operation \(V_T\) on the target system \(T\) satisfying \(V_T^d=I_T\). The multi-receiver extension allows the remote implementation of a joint rotation with an arbitrary angle on \(N\) target qubits. With the controller's authorisation, the sender only needs to hold one resource particle of the shared \((N+2)\)-qubit graph state. The correction operation on the sender side is jointly determined by the measurement outcomes of all the receivers. The combination of the dimensional and multi-receiver extensions also broadens the allowed class of operations applied at the receivers. For \(N\) receivers with \(d\)-dimensional systems, the joint stator eigenoperator relation holds if and only if
\(V_{O_j}^{d}=e^{\ii\phi_j}\id_{O_j}\) for \(j=1,\ldots,N\) and \(\sum_{j=1}^{N}\phi_j\equiv0\pmod{2\pi}\),
where \(V_{O_j}\) is the unitary operator on receiver \(j\)'s target \(O_j\), \(\id_{O_j}\) is its identity operator, and \(\phi_j\) are real phases.
\end{abstract}
\maketitle\section{\label{sec:introduction}Introduction}

The task of remote implementation of operations (RIO) is to apply the quantum operation that is required by the sender to the remote unknown state held by the receiver. Like other quantum information-processing tasks, such as teleportation~\cite{Bennett1993Teleportation}, dense coding~\cite{Bennett1992DenseCoding} and remote-state preparation~\cite{Bennett2001RemoteStatePreparation}, RIO also utilises shared entanglement~\cite{Einstein1935EPR,Horodecki2009Entanglement} as a resource for nonlocal quantum information processing. However, graph-state RIO differs from teleportation as it does not rely on the transfer of the unknown quantum state but on pre-shared entanglement and local operations and classical communication (LOCC).

In 1999, Ref.~\cite{GottesmanChuang1999Teleportation} theoretically constructed a way to utilise specially prepared entangled states and quantum teleportation to implement multiple quantum gates, including the CNOT gate. A proof-of-concept experiment also demonstrated a teleported CNOT gate using photonics afterwards~\cite{Huang2004TeleportationCNOT}. Such demonstrations also include a gate that is teleported between logical qubits encoded in superconducting cavities~\cite{Chou2018GateTeleportation}. Experiments closer to practical network conditions also exist, including remote quantum gates being established between photonic nodes separated by 7 km~\cite{liuNonlocalPhotonicQuantum2024}. Quantum gate teleportation has been successfully demonstrated between photonically interconnected trapped-ion modules~\cite{mainDistributedQuantumComputing2025a}. Higher-dimensional and cross-dimensional settings have also been explored in proof-of-concept experiments. There is a demonstration of gate teleportation between qubit and ququart systems on a programmable silicon-photonic chip~\cite{chiExperimentalCrossdimensionalProgrammable2026}.

Given that remote operations can be implemented via bidirectional quantum teleportation, a natural question is whether we can exploit the specific mathematical structure of the operations to reduce the quantum resources required and simplify the implementation procedure.

Partially unknown operation protocols explore the same direction.
The operation performed by the sender belongs to a restricted set.
Specifically, its matrix pattern is already constrained while some of the parameters or phases remain unknown~\cite{wangRemoteImplementationsPartially2006b}.
It was shown that the restricted structure, the measurement outcomes, and the recovery operations should be compatible~\cite{wangRemoteImplementationsPartially2006b}.
Studies of the entanglement cost of the partially unknown operations identify a restriction on the entanglement resource based on the Schmidt rank~\cite{luoRemoteImplementationPartially2013}.

This question also motivates the study of stator-based remote operations.
A stator is a state-operator object which links the receiver-side encoding and the sender-side operation through an eigenoperator relation.
Thus, shared entanglement and LOCC can map the local operation onto the effect on the remote system~\cite{Reznik2002StateOperator}.
Then there are protocols which introduce a controller and become controlled remote implementation protocols.
These protocols make the remote operation depend on the collaboration with the controller~\cite{wangCombinedControlledRemote2007,He2015BidirectionalCRIO}.

Afterwards, the graph-state controlled remote implementation of operations (CRIO) protocol extended the stator-based RIO into a controlled multi-party RIO.
Its multi-participant graph state allows operations on remote unknown states by constructing a stator through LOCC, when such operations are allowed by the controller~\cite{qiuControlledRemoteImplementation2023}.

Recently, there has been theoretical work considering multi-layer controlled remote implementation of partially unknown single-qudit operations~\cite{liMultilayerControlledRemote2025}.
Quantum gate broadcasting has also been developed, where a phase encoded in higher-dimensional qudit gates can be broadcast to multiple receivers~\cite{sukenoQuantumGateBroadcasting2026}.

Can we increase the scope of stators so that further applications can be developed? What are our degrees of freedom to increase the scope?

The most direct way of increasing the scope of stators is to generalise them to qudit systems instead of qubit systems. Recently, the preparation of qudits directly utilising the degrees of freedom of a single physical system has attracted the interest of multiple researchers. For example, the preparation and measurement of photonic qutrits utilising the spatial modes of a single photon have been demonstrated experimentally~\cite{Kolenderski2012PhotonicQutrit}. Recent theoretical work also suggests the construction of noise-protected superconducting qutrits~\cite{Vakili2026ProtectedQudits}. The encoding of quantum states into the path degree of freedom of photons was used to prepare a four-particle qutrit Greenberger--Horne--Zeilinger (GHZ) state, which has the same form as the resource state required in our \(d=3, N=2\) case~\cite{huObservationGenuineHighdimensional2025}.

Could we further broaden the scope of candidate encoding operators on the receiver side, given that the generalised Pauli-\(X\) operator on the sender side and the stator form remain unchanged?

We build on the graph-state CRIO protocol~\cite{qiuControlledRemoteImplementation2023} and extend it from qubits to arbitrary finite dimensions. We also extend it from a single receiver to multiple receivers in the one-sender case.

While keeping the sender-side operation and the stator form unchanged, the receiver can choose from a broader range of encoding operators to increase the versatility of remote operations.

Even as the number of receivers increases, the sender still only requires a single resource particle of fixed dimension. The sender can simultaneously control multiple spatially separated target systems through joint evolution by applying only local operations. At the same time, the protocol ensures that every receiver plays an active role in the joint operation, since the sender's correction operation depends on the measurement outcome of each receiver.

In Section~\ref{qudit:sec:stator-condition}, we show that the stator eigenoperator relation holds for any unitary operator \(V_T\) satisfying \(V_T^d=I_T\).
\[
X_{d,B}S_d(V_T)=S_d(V_T)V_T.
\]
Another problem is whether this stator-based RIO can be extended to remotely implement the same continuous angle at multiple receivers.
We then find that broadcasting the operation angle to a product of equal-angle local operations is incompatible with the two-branch stator used here. Hence, a joint rotation that requires co-operation among the receivers is developed.
\mbox{\(U_N:=\bigotimes_{j=1}^{N}X_{O_j},\quad e^{\ii\theta U_N},\)} where \(N\) is the number of receivers, \(O_j\) is receiver \(j\)'s target qubit, \(X_{O_j}\) is its Pauli-\(X\) operator, and \(\theta\) is the rotation angle.
The final contribution combines the dimensional and multi-receiver extensions.
Compared with the single-receiver case, the condition is broadened so that each receiver's local operation can equal the identity up to a phase after being applied \(d\) times.
These phases must cancel exactly in the tensor product describing the joint operation.
\[
W:=\bigotimes_{j=1}^{N}V_{O_j},
\qquad W^d=I_N.
\]
Here, \(V_{O_j}\) acts on receiver \(j\)'s target \(O_j\), and \(I_N\) is the joint identity.

The dimensional extension is presented in Section~\ref{qudit:sec:general-construction}.
Section~\ref{qubit:sec:controlled-joint} develops the multi-receiver joint operation, with the arbitrary-\(N\) result in Section~\ref{qubit:sec:N-receivers}. Their unified construction and the equivalent local phase conditions are presented in Section~\ref{qubit:sec:combined-extensions}.

\section{\label{qudit:sec:general-construction}General Qudit Stator Construction}

\begingroup
\setlength{\abovedisplayskip}{4pt plus 1pt minus 1pt}
\setlength{\belowdisplayskip}{4pt plus 1pt minus 1pt}
\setlength{\belowdisplayshortskip}{4pt plus 1pt minus 1pt}
\subsection{\label{qudit:sec:general-d-protocol}General \(d\)-Dimensional Construction}

Consider a \(d\)-dimensional extension of the tripartite graph-state CRIO protocol introduced in Ref.~\cite{qiuControlledRemoteImplementation2023}. Alice and Bob hold the resource particles \(A\) and \(B\), respectively, while Charlie holds both \(C\) and the target system \(T\).
Figure~\ref{qudit:fig:protocol-diagram} shows the resource and protocol steps.

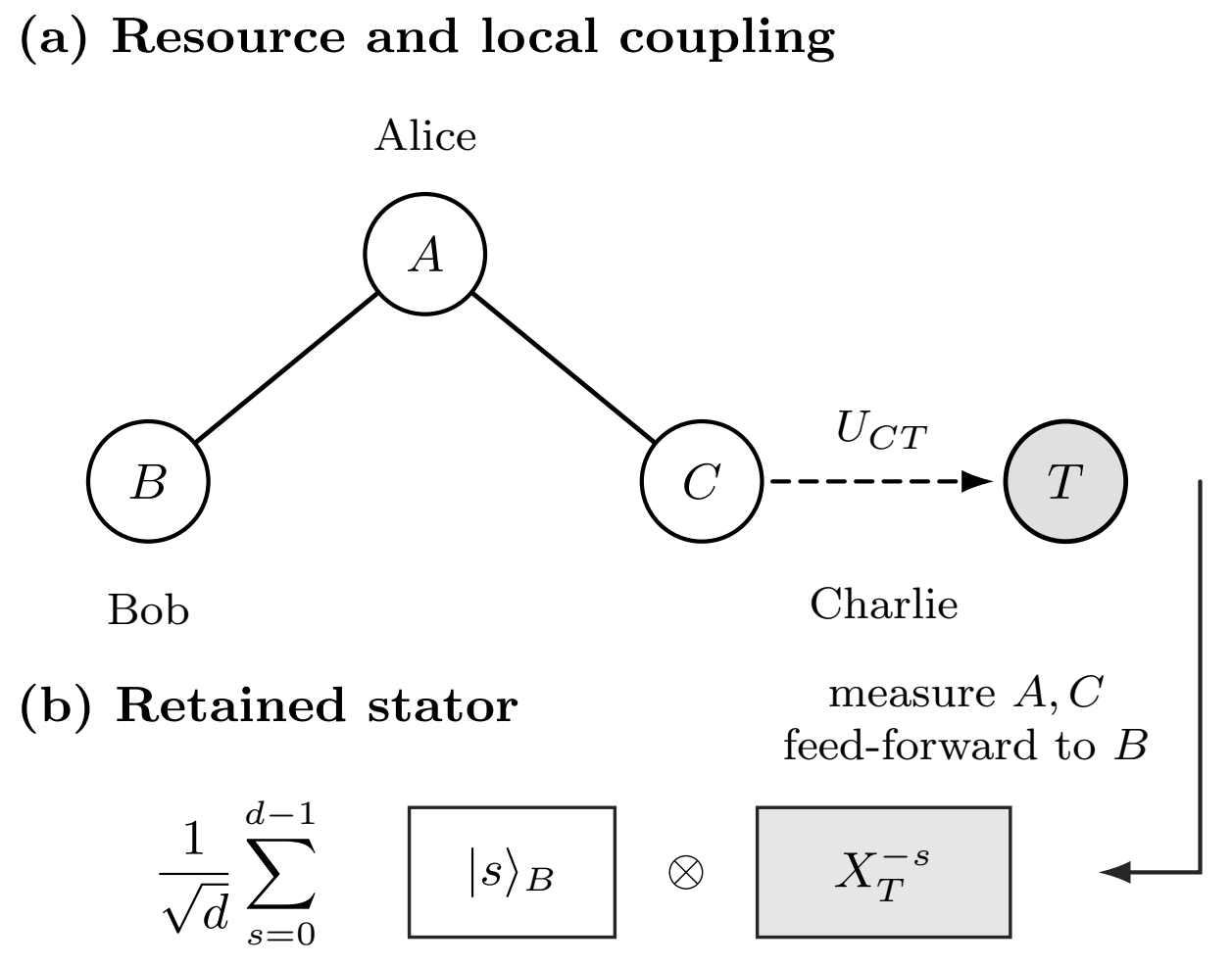
\begin{figure}[!htb]
\centering
\resizebox{\columnwidth}{!}{\begin{tikzpicture}[paper,y=1.15cm]
\path[use as bounding box] (0,-3.15) rectangle (8.1,2.38);
\node[heading] at (0,2.08) {(a) Resource and local coupling};
\node[anc] (alice) at (2.7,.9) {$A$};
\node[anc] (bob) at (0.95,-.35) {$B$};
\node[anc] (charlie) at (4.45,-.35) {$C$};
\node[tgt] (target) at (6.75,-.35) {$T$};
\draw[edge] (alice)--(bob) (alice)--(charlie);
\draw[local] (charlie)--node[midway,above=2.5pt,hint] {$U_{CT}$} (target);
\node[hint,above=1.5mm of alice] {Alice};
\node[hint,below=2mm of bob] {Bob};
\node[hint] at (5.6,-1.02) {Charlie};
\draw[flowarrow] (7.6,-.35)--(7.6,-2.5)--(6.95,-2.5);
\node[hint,anchor=east] at (7.4,-1.65) {measure $A,C$\\feed-forward to $B$};
\node[heading] at (0,-1.6) {(b) Retained stator};
\node at (1.5,-2.5) {$\dfrac1{\sqrt d}\displaystyle\sum_{s=0}^{d-1}$};
\node[draw=black!85,fill=white,line width=.6pt,
 minimum width=1.3cm,minimum height=.82cm] at (3.25,-2.5) {$|s\rangle_B$};
\node at (4.35,-2.5) {$\otimes$};
\node[draw=black!85,fill=black!10,line width=.6pt,
 minimum width=1.6cm,minimum height=.82cm] at (5.6,-2.5) {$X_T^{-s}$};
\end{tikzpicture}}
\caption{\label{qudit:fig:protocol-diagram}Tripartite resource and Bob--target stator. Solid edges denote $CZ$ gates; the dashed arrow denotes the local controlled coupling. White and shaded circles represent resource and target systems, respectively. Alice measures $A$ in the generalised $X$ basis, and Bob corrects with $X_B^{m_A}$. Charlie then measures $C$ in the same basis, and Bob corrects with $Z_B^{m_C}$. Panel (b) shows the stator after both corrections, not a graph state.}
\end{figure}

The equal-superposition state and the primitive \(d\)th root of unity are defined as
\begin{equation}
\label{qudit:eq:plus-omega}
|+_d\rangle
=
\frac1{\sqrt d}
\sum_{r=0}^{d-1}|r\rangle,
\qquad
\omega=e^{2\pi \ii/d}.
\end{equation}
Thus, each edge of the graph is represented by a controlled-\(Z\) gate,
\begin{equation}
\label{qudit:eq:controlled-phase}
CZ_{MN}
=
\sum_{r,s=0}^{d-1}
\omega^{rs}|r,s\rangle\langle r,s|_{MN}.
\end{equation}
The Alice-centred star-graph resource is defined as
\begin{equation}
\label{qudit:eq:graph-construction}
|h_d\rangle_{ABC}
=
CZ_{AC}CZ_{AB}|+_d\rangle_A|+_d\rangle_B|+_d\rangle_C.
\end{equation}

Expanding Eq.~\eqref{qudit:eq:graph-construction} in the computational basis gives
\begin{equation}
\label{qudit:eq:resource-state}
|h_d\rangle_{ABC}
=
\frac1{d^{3/2}}
\sum_{j,p,q=0}^{d-1}
\omega^{j(p+q)}
|j\rangle_A|p\rangle_B|q\rangle_C.
\end{equation}
This is the corresponding \(d\)-dimensional counterpart of the tripartite star resource used in the original graph-state protocol~\cite{qiuControlledRemoteImplementation2023}. The explicit display of the computational basis in Eq.~\eqref{qudit:eq:resource-state} allows a direct labelling of the shifting operation when Charlie encodes it with the target shift through the controlled target operation.

\subsection{\label{qudit:sec:controlled-target}Charlie's Local Encoding of the Target System}

For an arbitrary target state \(|\psi\rangle_T\) held by Charlie, define the generalised Pauli-\(X\) shift operator \(X_T\) by:
\begin{equation}
X_T|t\rangle_T=|t+1\pmod d\rangle_T,
\qquad
X_T^d=I_T.
\label{qudit:eq:standard-shift}
\end{equation}
Here, \(I_T\) denotes the identity on \(T\).
Equation~\eqref{qudit:eq:standard-shift} fixes the cyclic-shift convention used throughout this work for the generalised Pauli-\(X\) shift operator~\cite{Gottesman1999HigherDimensions,GottesmanKitaevPreskill2001Oscillator}.
In the qubit case, $X$ is self-inverse, while in higher dimensions its inverse has the distinct form \(X_T^{d-1}\). This distinction is reflected in the negative-power convention \(X_T^{-s}\) in the stator of Eq.~\eqref{qudit:eq:stator-after-corrections}.

According to the encoding-labelling step of the tripartite protocol
in Ref.~\cite{qiuControlledRemoteImplementation2023}, Charlie applies the \(d\)-dimensional controlled-shift unitary operator:
\begin{equation}
U_{CT}
=
\sum_{q=0}^{d-1}|q\rangle\langle q|_C\otimes X_T^q.
\label{qudit:eq:controlled-shift}
\end{equation}
Applying the controlled-shift unitary operator \(U_{CT}\) defined by Eq.~\eqref{qudit:eq:controlled-shift} to the resource state in Eq.~\eqref{qudit:eq:resource-state} gives the resulting joint state:
\begin{equation}
\label{qudit:eq:post-controlled-state}
\begin{aligned}
|\Psi_0\rangle
&=
(I_{AB}\otimes U_{CT})
\bigl(|h_d\rangle_{ABC}\otimes |\psi\rangle_T\bigr)\\
&=
\frac1{d^{3/2}}
\sum_{j,p,q=0}^{d-1}
\omega^{j(p+q)}
|j\rangle_A|p\rangle_B|q\rangle_C
\otimes X_T^q|\psi\rangle_T.
\end{aligned}
\end{equation}
Hence, the shift operation \(X_T^q\) is now labelled by the computational-basis value \(q\) of qudit \(C\).

\subsection{\label{qudit:sec:measurement-feedforward}Measurement and Feed-Forward}

Following the controller-authorisation step in the original protocol~\cite{qiuControlledRemoteImplementation2023}, Alice applies a generalised Pauli-\(X\) measurement, with outcome \(m_A\) in the common basis defined as:
\begin{equation}
|m_X\rangle
=\frac1{\sqrt d}\sum_{j=0}^{d-1}\omega^{-mj}|j\rangle.
\label{qudit:eq:generalized-x-basis}
\end{equation}
Applying the measurement basis in Eq.~\eqref{qudit:eq:generalized-x-basis} to the state in Eq.~\eqref{qudit:eq:post-controlled-state} requires the root-of-unity identity
\begin{equation}
\sum_{j=0}^{d-1}\omega^{jM}
=\begin{cases}d, & M\equiv0\pmod d,\\
0, & M\not\equiv0\pmod d
\end{cases}
\label{qudit:eq:root-filter}
\end{equation}
with \(M=p+q+m_A\) in this case.
Equation~\eqref{qudit:eq:root-filter} acts as a selection in which only terms satisfying \(p+q+m_A\equiv0\pmod d\) remain. This requires Bob to apply \(X_B^{m_A}\) to cancel out the byproduct. Here, \(X_B|x\rangle_B=|x+1\bmod d\rangle_B\). Afterwards, relabelling Bob's value as \(s\) gives
\begin{equation}
|\Psi_1\rangle
=\frac1{\sqrt d}\sum_{s=0}^{d-1}
|s\rangle_B|(-s\bmod d)\rangle_C\otimes X_T^{-s}|\psi\rangle_T.
\label{qudit:eq:inverse-paired-state}
\end{equation}

Still following the original protocol~\cite{qiuControlledRemoteImplementation2023}, generalising Charlie's \(X\)-basis ancilla measurement and Bob's \(Z_B\) correction gives a second measurement-and-feed-forward round based on Eq.~\eqref{qudit:eq:inverse-paired-state}.
Charlie measures \(C\) using the same generalised \(X\) basis defined in Eq.~\eqref{qudit:eq:generalized-x-basis}. The result \(m_C\) is then equivalent to the phase \(\omega^{-m_Cs}\) acting on Eq.~\eqref{qudit:eq:inverse-paired-state}, giving the normalised Bob--target state:
\begin{equation}
|\Psi_{m_C}\rangle
=\frac1{\sqrt d}\sum_{s=0}^{d-1}
\omega^{-m_Cs}|s\rangle_B\otimes X_T^{-s}|\psi\rangle_T.
\label{qudit:eq:charlie-normalized-branch}
\end{equation}
After Charlie informs Bob of \(m_C\), Bob applies
\begin{equation}
Z_B^{m_C}|s\rangle_B=\omega^{m_Cs}|s\rangle_B.
\label{qudit:eq:bob-phase-correction}
\end{equation}
The correction in Eq.~\eqref{qudit:eq:bob-phase-correction} then cancels the phase in Eq.~\eqref{qudit:eq:charlie-normalized-branch}.
It leaves the final stator correlation between Bob and the target system:
\begin{equation}
S_d=\frac1{\sqrt d}\sum_{s=0}^{d-1}|s\rangle_B\otimes X_T^{-s}.
\label{qudit:eq:stator-after-corrections}
\end{equation}

\subsection{\label{qudit:sec:stator-condition}Condition for the Stator Eigenoperator Relation}
In this kind of stator-like protocol, a natural question is under what condition the eigenoperator relation holds in general.
To examine this question, replace \(X_T\) by an arbitrary unitary operator \(V_T\) and define the general normalised stator.
\begin{equation}
\begin{gathered}
S_d(V_T)
=\frac1{\sqrt d}\sum_{s=0}^{d-1}|s\rangle_B\otimes V_T^{-s},\\
X_{d,B}|s\rangle_B=|s+1\bmod d\rangle_B.
\end{gathered}
\label{qudit:eq:general-stator-and-shift}
\end{equation}
We also write \(X_B=X_{d,B}\).
For a remote operation to be established, Bob's local operation should be mapped to the corresponding target-side operation by the stator, as follows:
\begin{equation}
X_{d,B}S_d(V_T)=S_d(V_T)V_T.
\label{qudit:eq:stator-eigenoperator-relation}
\end{equation}
The specific stator in Eq.~\eqref{qudit:eq:stator-after-corrections} is a special case of \(S_d(V_T)\).
To find the equivalent condition for the stator relationship, Eq.~\eqref{qudit:eq:general-stator-and-shift} can be used. For labels \(1,\ldots,d-1\), note that Eq.~\eqref{qudit:eq:stator-eigenoperator-relation} holds for each term universally.
The only separate comparison is the component
\(|d-1\rangle_B\mapsto|0\rangle_B\). Hence, the two sides agree here if and only if \(V_T^{-(d-1)}=V_T\), or more simply \(V_T^d=\id_T\).
Hence, a more general operation class, not restricted to \(X_T\), is found: any target-side unitary operator \(V_T\) satisfying \(V_T^d=\id_T\).
\begin{equation}
X_{d,B}S_d(V_T)=S_d(V_T)V_T
\quad\Longleftrightarrow\quad
V_T^d=\id_T.
\label{qudit:eq:stator-period-iff}
\end{equation}
Since \(X_T\) obeys \(X_T^d=\id_T\), it is automatically allowed in the stator relation.

In order to quantitatively measure how much versatility the generalisation provides for receiver-side operations, we could consider the continuous degrees of freedom in choosing the encoding operator.
In the original CRIO protocol~\cite{qiuControlledRemoteImplementation2023}, the receiver could choose a Pauli operator along any direction,
\[
\sigma_{\mathbf n}=n_x\sigma_x+n_y\sigma_y+n_z\sigma_z,
\]
where
\[
n_x^2+n_y^2+n_z^2=1.
\]
Hence, the receiver has two independent degrees of freedom when choosing the encoding operator.

In order to study the case of a \(d\)-dimensional system, we first consider an arbitrary \(d\times d\) unitary matrix \(U\), which has \(d^2\) complex entries, corresponding to \(2d^2\) real parameters.
\[
U=(\mathbf u_1,\mathbf u_2,\ldots,\mathbf u_d),
\qquad U^\dagger U=I_d.
\]
Applying the normalisation and orthogonality conditions gives the following constraints:
\[
\begin{aligned}
\mathbf u_i^\dagger\mathbf u_i&=1,
&&i=1,\ldots,d,\\
\mathbf u_i^\dagger\mathbf u_j&=0,
&&1\leq i<j\leq d.
\end{aligned}
\]
These two conditions introduce \(d\) real constraints and \(\frac{d(d-1)}{2}\) complex constraints, respectively. Hence, the number of independent real parameters is
\[
2d^2-d-2\times\frac{d(d-1)}{2}=d^2.
\]

According to Eq.~\eqref{qudit:eq:stator-period-iff}, we also need to consider the periodicity condition that the encoding operator satisfies, which is \(V_T^d=\id_T\). If we diagonalise \(V_T\), we get
\[
V_T=PDP^\dagger,
\]
where \(P\) is a unitary matrix and \(D\) is a diagonal matrix,
\[
D=\operatorname{diag}(e^{\ii\phi_1},\ldots,e^{\ii\phi_d}).
\]
Hence, by applying the periodicity condition, we obtain
\[
V_T^d=PD^dP^\dagger=\id_T,
\]
\[
e^{\ii d\phi_j}=1
\quad\Longrightarrow\quad
\phi_j=\frac{2\pi k_j}{d},
\qquad k_j\in\{0,\ldots,d-1\}.
\]
Here we can find that \(\phi_j\) can only take discrete values, whereas it could initially vary continuously. Hence, we lose \(d\) continuous degrees of freedom.

The maximum is attained when \(k_j=j-1\) for \(j=1,\ldots,d\). Hence, the maximum number of continuous degrees of freedom is
\[
d^2-d=d(d-1).
\]

Hence, when \(d=2\), our result is consistent with the original CRIO protocol, where we have two continuous degrees of freedom. However, as the dimension of the system increases, the number of degrees of freedom of the receiver in choosing the encoding operator increases quadratically, which broadens the range of choices for the further design of different classes of remote operations.

When the relation in Eq.~\eqref{qudit:eq:stator-period-iff} holds, the same technique as that in Ref.~\cite{qiuControlledRemoteImplementation2023} can be used.
Repeated application of this relation gives the relation for any integer power:
\begin{equation}
X_{d,B}^{\ell}S_d(V_T)
=S_d(V_T)V_T^{\ell},
\qquad \ell\in\mathbb Z.
\label{qudit:eq:arbitrary-power-relation}
\end{equation}
Hence, the power relation extends to analytic functions, giving the algebraic mapping
\begin{equation}
f(X_{d,B})S_d(V_T)
=S_d(V_T)f(V_T).
\label{qudit:eq:analytic-function-relation}
\end{equation}
For deterministic remote implementation of \(f(V_T)\), Bob's operation \(f(X_{d,B})\) must be unitary.

\begin{figure*}[!t]
\centering
\newcommand{\resourceket}[1]{\lvert #1\rangle}
\resizebox{0.96\textwidth}{!}{\begin{tikzpicture}[
 x=1cm,y=1cm,>=Latex,inner sep=1pt,outer sep=0.35pt,
 font=\rmfamily\small,text=black,
 head/.style={font=\rmfamily\bfseries\small,anchor=west},
 sub/.style={font=\rmfamily\footnotesize,text=black!80},
 site/.style={circle,draw=black,fill=white,minimum size=6.3mm,inner sep=0pt,line width=.75pt},
 cz/.style={draw=black,line width=.85pt},
 advance/.style={-{Latex[length=2mm,width=1.4mm]},draw=black!85,line width=.75pt},
 ]
\path[use as bounding box] (0,-0.15) rectangle (17.45,6.8);
\draw[black,line width=.65pt] (0,6.13)--(17.45,6.13);
\draw[black!45,line width=.4pt] (0,3.13)--(17.45,3.13);
\node[head] at (.06,6.48) {(a)\quad Resource preparation};
\node[head] at (5.26,6.48) {(b)\quad After Alice's $X$ measurement};
\node[head] at (11.36,6.48) {(c)\quad After Charlie's $X$ measurement};
\foreach \r/\y/\hub/\leaf in {u/4.64/a/c,l/1.67/c/a}{
 \begin{scope}[shift={(3.60,\y)}]
 \node[site] (\r a) at (0,.72) {$a$};
 \node[site] (\r b) at (-1.07,0) {$b$};
 \node[site] (\r c) at (0,-.72) {$c$};
 \node[site] (\r d) at (1.10,0) {$d$};
 \foreach \q in {b,d,\leaf} \draw[cz] (\r\hub)--(\r\q);
 \end{scope}
}
\node[anchor=west,align=left,font=\rmfamily\bfseries\footnotesize] at (.05,4.96) {Alice-\\centred};
\node[sub,anchor=west] at (.05,4.12) {Direct extension};
\node[anchor=west,align=left,font=\rmfamily\bfseries\footnotesize] at (.05,1.99) {Receiver-\\centred};
\node[sub,anchor=west] at (.05,1.15) {Apply $H_a,H_b,H_d$};
\foreach \y in {4.64,1.67}{
 \draw[advance] (5.16,\y)--(5.64,\y);
 \draw[advance] (10.66,\y)--(11.26,\y);
}
\node[sub] at (8.12,5.59) {Bob applies $X_b^{m_a}$};
\node at (8.12,4.64) {$\dfrac{\resourceket{000}+\resourceket{011}+\resourceket{101}+\resourceket{110}}{2}$};
\node at (8.12,3.70) {Even parity \quad $b=c\oplus d$};
\node[sub] at (8.12,2.62) {Bob applies $Z_b^{m_a}$};
\node at (8.12,1.67) {$\dfrac{\resourceket{000}+\resourceket{111}}{\sqrt{2}}$};
\node at (8.12,.73) {GHZ state \quad $b=c=d$};
\foreach \y/\sg in {5.45/+,4.71/-,2.48/+,1.60/-}{
 \node[sub] at (12.36,\y) {$\resourceket{\sg}_c$};
 \draw[advance] (12.89,\y)--(13.45,\y);
}
\node at (15.32,5.45) {$\resourceket{+}_b\resourceket{+}_d$};
\node at (15.32,4.71) {$\resourceket{-}_b\resourceket{-}_d$};
\node[font=\rmfamily\bfseries\small] at (14.62,3.70) {Product states};
\node at (15.32,2.48) {$\bigl(\resourceket{00}+\resourceket{11}\bigr)_{bd}/\sqrt{2}$};
\node at (15.32,1.60) {$\bigl(\resourceket{00}-\resourceket{11}\bigr)_{bd}/\sqrt{2}$};
\node[font=\rmfamily\bfseries\small] at (14.62,.73) {Bell states};
\draw[black,line width=.65pt] (0,.33)--(17.45,.33);
\node[sub,anchor=west] at (.06,.03) {Resource qubits only, without target coupling};
\node[sub] at (8.12,.03) {Qubit order $b,c,d$};
\node[sub] at (14.62,.03) {Remaining qubits $b,d$};
\end{tikzpicture}}
\caption{\label{qubit:fig:resource-comparison}Alice-centred and receiver-centred constructions without target coupling. Panel (c) shows the states of \(b,d\) before correction for Charlie's measurement outcome.}
\end{figure*}
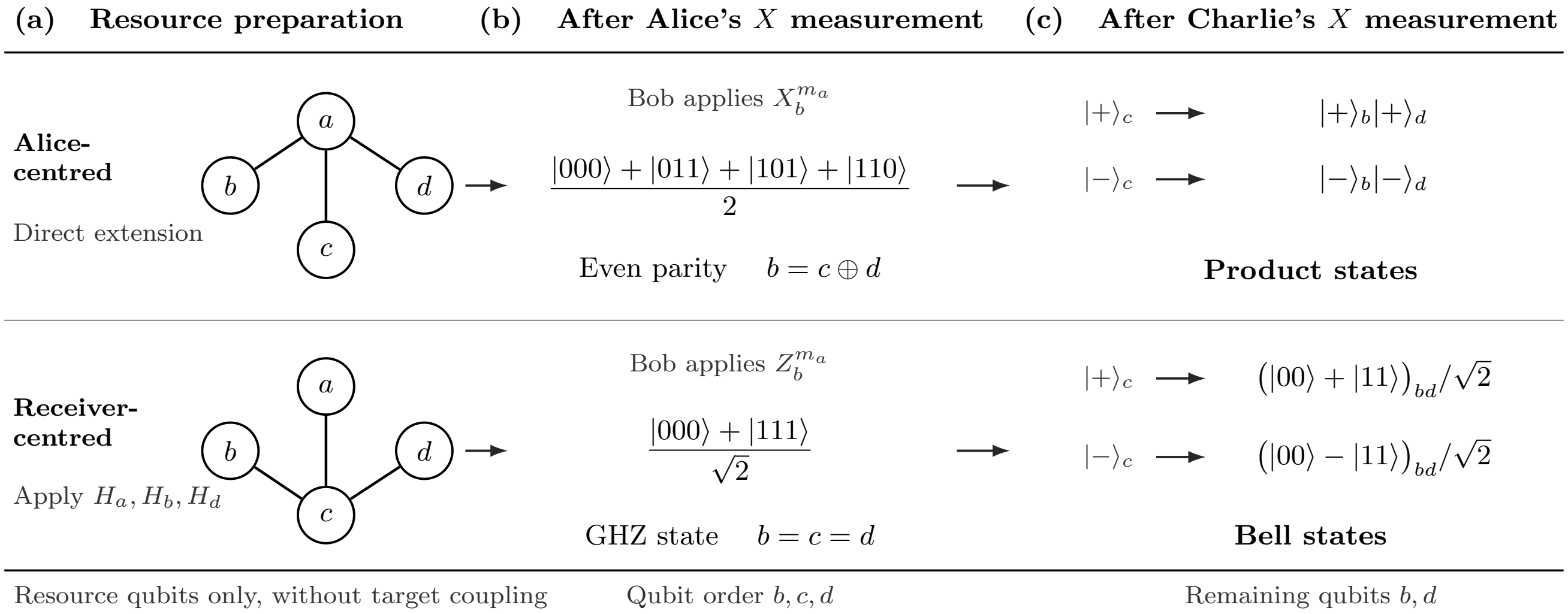

\subsection{\label{qudit:sec:operation-readout}Bob's Operation, Final Measurement, and Charlie's Correction}

After constructing the discrete mapping of operators by the stator, we now seek a continuous family of rotation operators to be mapped by the stator, following Ref.~\cite{qiuControlledRemoteImplementation2023}. In addition, a valid deterministic remote operation has to be unitary.

The simplest construction of a continuous family is the exponential function.
Its generator should be Hermitian for the resulting operation to be unitary.
While the cyclic-shift operator is generally non-Hermitian for \(d>2\), we need to construct
\begin{equation}
\begin{aligned}
H_B
&=X_B+X_B^{\dagger}
=X_B+X_B^{d-1},\\
H_T
&=X_T+X_T^{\dagger}
=X_T+X_T^{d-1}
\end{aligned}
\label{qudit:eq:hermitian-cyclic-generators}
\end{equation}
as Hermitian generators, hence giving a unitary exponential family.
Here we used \(X_B^d=I_B\) and \(X_T^d=I_T\). Their Hermiticity follows directly from
\begin{equation}
H_B^{\dagger}=(X_B+X_B^{\dagger})^{\dagger}=H_B,
\qquad
H_T^{\dagger}=(X_T+X_T^{\dagger})^{\dagger}=H_T.
\label{qudit:eq:hermitian-generator-check}
\end{equation}

Applying the power relation in Eq.~\eqref{qudit:eq:arbitrary-power-relation} to the two terms in Eq.~\eqref{qudit:eq:hermitian-cyclic-generators} gives
\begin{equation}
\begin{aligned}
H_BS_d
&=S_dH_T,\\
\text{Hence,}\quad e^{\ii\alpha H_B}S_d
&=S_de^{\ii\alpha H_T},
\qquad \alpha\in\mathbb{R}.
\end{aligned}
\label{qudit:eq:continuous-unitary-stator-relation}
\end{equation}

Bob applies \(e^{\ii\alpha H_B}\) and then measures \(B\) in the computational basis.
He informs Charlie of the outcome \(r\).
The corresponding target state is \(X_T^{-r}e^{\ii\alpha H_T}|\psi\rangle_T\).
Charlie applies the local correction \(X_T^r\) to cancel \(X_T^{-r}\), leaving \(e^{\ii\alpha H_T}|\psi\rangle_T\), as required.

However, when we construct the Hermitian generator \(H_T=V_T+V_T^\dagger\), the eigenvalues of \(V_T\) change as follows:
\[
e^{\ii 2\pi k/d}\longrightarrow
e^{\ii 2\pi k/d}+e^{-\ii 2\pi k/d}
=2\cos\frac{2\pi k}{d}.
\]
Due to the periodicity and even symmetry of the cosine function,
\[
\cos\frac{2\pi k}{d}
=\cos\frac{2\pi(d-k)}{d},
\]
we have \(\lfloor(d-1)/2\rfloor\) pairs of degenerate eigenvalues for the \(d\) distinct eigenvalues of \(V_T\).

Since every pair of degenerate eigenvalues leads to a loss of two continuous degrees of freedom, the choice of the Hermitian generator has a maximum of
\[
d^2-d-2\left\lfloor\frac{d-1}{2}\right\rfloor
\]
continuous degrees of freedom.

Despite the fact that the construction of the Hermitian generator leads to a linear loss of degrees of freedom, the remaining maximum number of continuous degrees of freedom still grows quadratically with respect to the total dimension.

\endgroup
\section{\label{qubit:sec:controlled-joint}Controlled Remote Joint Operations with Qubits}
We now examine a one-to-many extension of the CRIO protocol in Section~\ref{qudit:sec:general-construction}, in which the sender Bob remotely operates on target systems held by several distributed receivers.

\begin{figure*}[!t]
\centering
\resizebox{0.98\textwidth}{!}{\begin{tikzpicture}[paper,y=1.2cm]
\path[use as bounding box] (-0.2,-2.9) rectangle (18.85,4.12);
\node[heading] at (-0.05,3.88) {(a) Resource topology and local operations};
\node[heading] at (12.0,3.88) {(b) Feed-forward and readout};

\draw[labbox] (-0.05,1.25) rectangle (2.45,3.10);
\node[labname,anchor=south] at (1.20,3.14) {Alice};
\draw[labbox] (-0.05,-1.95) rectangle (2.45,-0.05);
\node[labname,anchor=north] at (1.20,-1.99) {Bob};
\draw[labbox] (3.10,-1.95) rectangle (5.30,1.95);
\node[labname,anchor=north] at (4.20,-1.99) {Charlie};
\draw[labbox] (5.95,1.25) rectangle (10.65,3.10);
\node[labname,anchor=south] at (8.30,3.14) {David};

\node[anc] (a) at (1.20,1.85) {$a$};
\node[anc] (b) at (1.20,-0.75) {$b$};
\node[anc] (c1) at (4.15,0.65) {$c$};
\node[tgt] (o1) at (4.15,-1.30) {$C$};
\node[anc] (c2) at (7.15,1.85) {$d$};
\node[tgt] (o2) at (9.95,1.85) {$D$};
\draw[edge] (c1)--(a) (c1)--(b) (c1)--(c2);

\node[gatebox] at (0.76,2.65) {$H$};
\node[gatebox] at (1.64,2.65) {$M_X$};
\node[gatebox] at (1.20,-1.50) {$H$};
\node[gatebox] at (4.15,1.48) {$M_X$};
\node[gatebox] at (6.72,2.65) {$H$};
\node[gatebox] at (7.60,2.65) {$M_X$};

\draw[local] (c1)--node[midway,right=3pt,hint] {$\mathrm{CNOT}$} (o1);
\draw[local] (c2)--node[midway,above=3pt,hint] {$\mathrm{CNOT}$} (o2);

\draw[flowarrow] (10.95,0.55)--(11.75,0.55);

\draw[labbox] (12.00,1.45) rectangle (18.60,3.10);
\node[labname,anchor=south] at (15.30,3.14) {Bob};
\node[anc] (br) at (12.90,2.28) {$b$};
\node[hint,align=left] at (15.85,2.28) {$Z_b^m$\\[3pt]$e^{\mathrm{i}\theta X_b}\;\longrightarrow\;M_Z$};

\draw[ccpath] (15.30,1.45)--(15.30,0.45);
\node[labname,anchor=west] at (15.40,0.95) {$r$};

\draw[labbox] (12.50,-1.95) rectangle (14.40,-0.05);
\node[labname,anchor=north] at (13.45,-1.99) {Charlie};
\node[tgt] (out0) at (13.45,-1.30) {$C$};
\node[gatebox] (corr0) at (13.45,-0.48) {$X_{C}^{r}$};
\draw[cc] (15.30,0.45)--(13.45,0.45)--(corr0.north);

\draw[labbox] (16.20,-1.95) rectangle (18.10,-0.05);
\node[labname,anchor=north] at (17.15,-1.99) {David};
\node[tgt] (out1) at (17.15,-1.30) {$D$};
\node[gatebox] (corr1) at (17.15,-0.48) {$X_{D}^{r}$};
\draw[cc] (15.30,0.45)--(17.15,0.45)--(corr1.north);

\node[hint] at (5.30,-2.60) {$m=m_a\oplus m_c\oplus m_d$};
\node[formula,font=\small] at (15.30,-2.60) {$e^{\mathrm{i}\theta\left(X_C\otimes X_D\right)}$};
\end{tikzpicture}}
\caption{\label{qubit:fig:toy-protocol}Two-receiver protocol. Solid edges specify the initial $CZ$ resource; boxes identify laboratories. Marked $H$ gates precede local controlled-NOT (CNOT) gates and $X$-basis measurements. $M_X$ and $M_Z$ denote $X$-basis and computational-basis measurements, respectively. Bob's net phase correction combines Alice's authorisation result with receiver byproducts, before rotation and readout. Double arrows carry classical $r$ to the local corrections.}
\end{figure*}
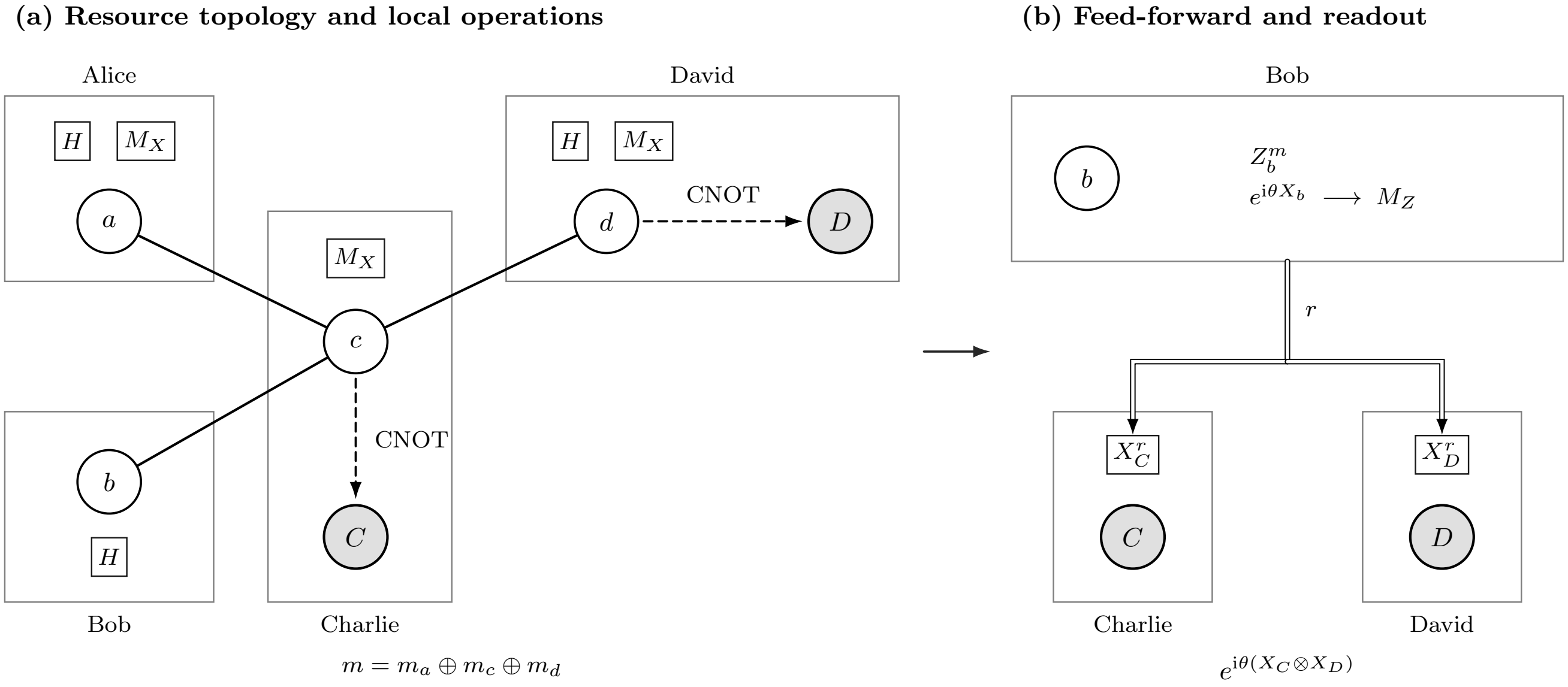

The simplest specific case is the two-receiver case, where Charlie and David hold the target systems \(C\) and \(D\), respectively. The final remote target-side rotation should act on both receivers simultaneously. The broadcasting method using a relatively higher-dimensional sender compared with the receivers has been studied in Ref.~\cite{sukenoQuantumGateBroadcasting2026}. Here, we consider the case where all participants' individual systems in the protocol have the same dimension. Applying the same local rotation to both receivers would give
\begin{align}
e^{\ii\theta X_C}\otimes e^{\ii\theta X_D}
={}&\cos^2\theta\,\id_C\id_D
\nonumber\\
&+\ii\sin\theta\cos\theta
  (X_C\id_D+\id_CX_D)
\nonumber\\
&-\sin^2\theta\,X_CX_D .
\label{qubit:eq:local-rotation-expansion}
\end{align}
The two-branch stator constructed below contains only the identity and the product of the two Pauli-\(X\) operators. Hence, it cannot provide terms mixing identity and Pauli-\(X\) operators that are required for this broadcasting task. We instead consider a joint rotation within this constraint of the binary stator.

\[
\begin{aligned}
U_{CD}&:=X_CX_D,\\
e^{\ii\theta U_{CD}}
&=\cos\theta\,\id_C\id_D
+\ii\sin\theta\,U_{CD}.
\end{aligned}
\]

\subsection{\label{qubit:sec:two-receiver-protocol}Four-Node Two-Receiver Construction}

We first examine the most direct Alice-centred extension under the original CRIO correction rules.
Alice's qubit \(a\) is at the centre, with edges \(a-b\), \(a-c\), and \(a-d\).
In this direct extension, the rules require both \(c\) and \(d\) to be measured before Bob's operation.
However, correcting the byproduct of measuring \(c\) requires \(d\), while correcting the byproduct of measuring \(d\) requires \(c\).
This direct construction therefore cannot complete the required mutual corrections.
We instead use a receiver-centred construction.

The participants share a four-qubit graph state. Alice, Bob, Charlie, and David hold qubits corresponding to graph vertices \(a\), \(b\), \(c\), and \(d\), respectively. Charlie and David also hold the target qubits \(C\) and \(D\). They couple their target qubits locally to \(c\) and \(d\), respectively.

Charlie and David play equivalent roles as receivers in the target operation, while Alice acts as their common controller. Inspired by the asymmetric graph-state construction~\cite{dengAsymmetricControlledRemote2024a}, we construct the four-node resource in which Charlie's qubit \(c\) is placed at the centre and connected to \(a\), \(b\), and \(d\). Even though Alice's qubit \(a\) is only connected to Charlie's qubit \(c\), Alice still authorises the protocol for both receivers with her local measurement, as in the original protocol~\cite{qiuControlledRemoteImplementation2023}. The choice of \(c\) as the centre of the graph does not distinguish Charlie and David as receivers. The corresponding construction obtained by exchanging Charlie and David has the same form of protocol and the same target operation.

To give an overview of the construction, the protocol is shown in Figure~\ref{qubit:fig:toy-protocol}. The local Hadamard gates act on the resource state in Eq.~\eqref{qubit:eq:star-state} to give a GHZ state on \(a,b,c,d\). Then, the same local-encoding, measurement, and LOCC procedure gives the final stator \(S_{XX}\) on \(b,C,D\). Afterwards, Bob's rotation and measurement, followed by the local corrections performed by Charlie and David, implement \(e^{\ii\theta U_{CD}}\).

\subsubsection{\label{qubit:sec:phase-I}Preparation of the Four-Qubit GHZ State}

The initial graph-state resource is
\begin{equation}
|g_4\rangle
=\mathrm{CZ}_{c,a}\mathrm{CZ}_{c,b}\mathrm{CZ}_{c,d}
|+\rangle_a|+\rangle_b|+\rangle_c|+\rangle_d .
\label{qubit:eq:star-state}
\end{equation}
Here, \(|\pm\rangle=(|0\rangle\pm|1\rangle)/\sqrt2\).
Starting from Eq.~\eqref{qubit:eq:star-state}, Alice, Bob, and David apply \(H_a,H_b,H_d\), respectively, while no Hadamard is applied to \(c\).
Using the identities \(H|+\rangle=|0\rangle\) and \(H|-\rangle=|1\rangle\), the Pauli-\(X\)-basis components of \(a,b,d\) are transformed into the computational basis, aligning their values with the value of \(c\). Hence, throughout this protocol, \(c\) and \(d\) will be coherent in computational-basis value. Thus, both receivers will share the same local gates in each branch. In particular, the all-zero component will be encoded by \(\id_{C}\id_{D}\), whereas the all-one component will be encoded by \(U_{CD}\). Explicitly,
\begin{equation}
|\mathrm{GHZ}_4\rangle_{a b c d}
=\frac{|0000\rangle_{a b c d}+|1111\rangle_{a b c d}}{\sqrt2}.
\label{qubit:eq:ghz-form}
\end{equation}

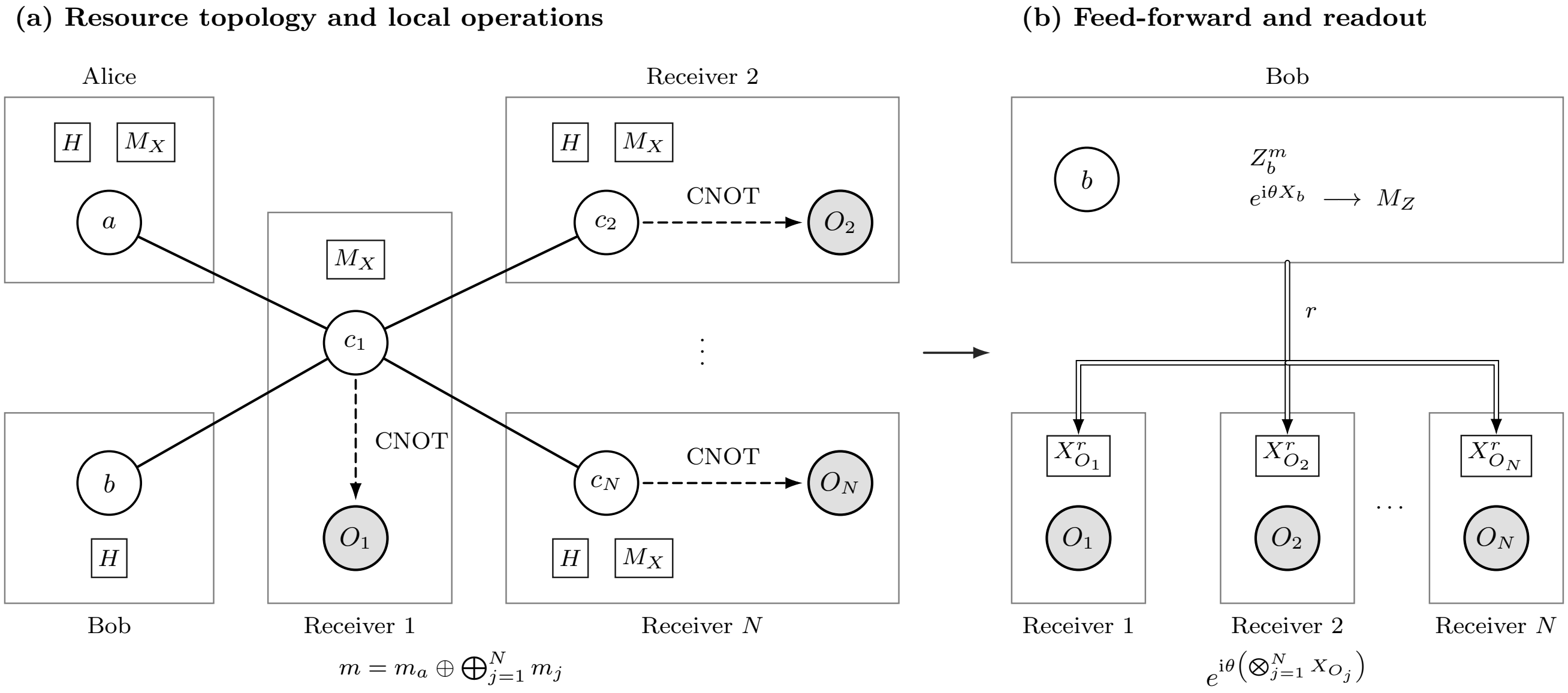
\begin{figure*}[!t]
\centering
\resizebox{0.98\textwidth}{!}{\begin{tikzpicture}[paper,y=1.2cm]
\path[use as bounding box] (-0.2,-2.9) rectangle (18.85,4.12);
\node[heading] at (-0.05,3.88) {(a) Resource topology and local operations};
\node[heading] at (12.0,3.88) {(b) Feed-forward and readout};

\draw[labbox] (-0.05,1.25) rectangle (2.45,3.10);
\node[labname,anchor=south] at (1.20,3.14) {Alice};
\draw[labbox] (-0.05,-1.95) rectangle (2.45,-0.05);
\node[labname,anchor=north] at (1.20,-1.99) {Bob};
\draw[labbox] (3.10,-1.95) rectangle (5.30,1.95);
\node[labname,anchor=north] at (4.20,-1.99) {Receiver 1};
\draw[labbox] (5.95,1.25) rectangle (10.65,3.10);
\node[labname,anchor=south] at (8.30,3.14) {Receiver 2};
\draw[labbox] (5.95,-1.95) rectangle (10.65,-0.05);
\node[labname,anchor=north] at (8.30,-1.99) {Receiver $N$};

\node[anc] (a) at (1.20,1.85) {$a$};
\node[anc] (b) at (1.20,-0.75) {$b$};
\node[anc] (c1) at (4.15,0.65) {$c_1$};
\node[tgt] (o1) at (4.15,-1.30) {$O_1$};
\node[anc] (c2) at (7.15,1.85) {$c_2$};
\node[tgt] (o2) at (9.95,1.85) {$O_2$};
\node[anc] (cn) at (7.15,-0.75) {$c_N$};
\node[tgt] (on) at (9.95,-0.75) {$O_N$};
\draw[edge] (c1)--(a) (c1)--(b) (c1)--(c2) (c1)--(cn);

\node[gatebox] at (0.76,2.65) {$H$};
\node[gatebox] at (1.64,2.65) {$M_X$};
\node[gatebox] at (1.20,-1.50) {$H$};
\node[gatebox] at (4.15,1.48) {$M_X$};
\node[gatebox] at (6.72,2.65) {$H$};
\node[gatebox] at (7.60,2.65) {$M_X$};
\node[gatebox] at (6.72,-1.50) {$H$};
\node[gatebox] at (7.60,-1.50) {$M_X$};

\draw[local] (c1)--node[midway,right=3pt,hint] {$\mathrm{CNOT}$} (o1);
\draw[local] (c2)--node[midway,above=3pt,hint] {$\mathrm{CNOT}$} (o2);
\draw[local] (cn)--node[midway,above=3pt,hint] {$\mathrm{CNOT}$} (on);
\node[hint] at (8.30,0.65) {$\vdots$};

\draw[flowarrow] (10.95,0.55)--(11.75,0.55);

\draw[labbox] (12.00,1.45) rectangle (18.60,3.10);
\node[labname,anchor=south] at (15.30,3.14) {Bob};
\node[anc] (br) at (12.90,2.28) {$b$};
\node[hint,align=left] at (15.85,2.28) {$Z_b^m$\\[3pt]$e^{\mathrm{i}\theta X_b}\;\longrightarrow\;M_Z$};

\draw[ccpath] (15.30,1.45)--(15.30,0.45);
\node[labname,anchor=west] at (15.40,0.95) {$r$};

\draw[labbox] (12.00,-1.95) rectangle (13.60,-0.05);
\node[labname,anchor=north] at (12.80,-1.99) {Receiver 1};
\node[tgt] (out0) at (12.80,-1.30) {$O_1$};
\node[gatebox] (corr0) at (12.80,-0.48) {$X_{O_1}^{r}$};
\draw[cc] (15.30,0.45)--(12.80,0.45)--(corr0.north);

\draw[labbox] (14.50,-1.95) rectangle (16.10,-0.05);
\node[labname,anchor=north] at (15.30,-1.99) {Receiver 2};
\node[tgt] (out1) at (15.30,-1.30) {$O_2$};
\node[gatebox] (corr1) at (15.30,-0.48) {$X_{O_2}^{r}$};
\draw[cc] (15.30,0.45)--(corr1.north);

\draw[labbox] (17.00,-1.95) rectangle (18.60,-0.05);
\node[labname,anchor=north] at (17.80,-1.99) {Receiver $N$};
\node[tgt] (out2) at (17.80,-1.30) {$O_N$};
\node[gatebox] (corr2) at (17.80,-0.48) {$X_{O_N}^{r}$};
\draw[cc] (15.30,0.45)--(17.80,0.45)--(corr2.north);

\node[hint] at (16.55,-1.00) {$\cdots$};
\node[hint] at (5.30,-2.60) {$m=m_a\oplus\bigoplus_{j=1}^N m_j$};
\node[formula,font=\small] at (15.30,-2.60) {$e^{\mathrm{i}\theta\left(\bigotimes_{j=1}^{N}X_{O_j}\right)}$};
\end{tikzpicture}}
\caption{\label{qubit:fig:N-receiver-topology}$N$-receiver generalisation of Figure~\ref{qubit:fig:toy-protocol}, shown for $N\geq3$ with intermediate receivers omitted. Solid edges specify the initial $CZ$ star, not the state after the annotated operations. The order is leaf $H$ gates, local CNOTs, $X$-basis measurements, then the feed-forward and readout in (b).}
\end{figure*}

\subsubsection{\label{qubit:sec:phase-II}Local Encoding and Stator Preparation}

Charlie applies a local controlled-\(X_C\) gate, and
David applies a local controlled-\(X_D\) gate:
\begin{equation}
\begin{aligned}
U_{cC}&=|0\rangle\!\langle0|_c\otimes\id_C
        +|1\rangle\!\langle1|_c\otimes X_C,\\
U_{dD}&=|0\rangle\!\langle0|_d\otimes\id_D
        +|1\rangle\!\langle1|_d\otimes X_D .
\end{aligned}
\label{qubit:eq:receiver-controlled-gates}
\end{equation}
Applying the local encodings in Eq.~\eqref{qubit:eq:receiver-controlled-gates} to the prepared GHZ state in Eq.~\eqref{qubit:eq:ghz-form} gives the encoded stator
\begin{equation}
S_{\mathrm{enc}}
=\frac1{\sqrt2}\left(
|0000\rangle_{a b c d}\otimes\id_C\id_D
+|1111\rangle_{a b c d}\otimes U_{CD}
\right).
\label{qubit:eq:written-state}
\end{equation}
Continuing from Eq.~\eqref{qubit:eq:written-state}, Alice's measurement still plays the controlling role, following the authorisation step in Ref.~\cite{qiuControlledRemoteImplementation2023}.
She measures \(a\) in the Pauli-\(X\) basis and sends the
result \(m_a\) to Bob (\(m_a=0\) for \(|+\rangle\) and
\(m_a=1\) for \(|-\rangle\)). Bob then corrects with \(Z_b^{m_a}\). Charlie and
David then measure \(c\) and \(d\) in the same Pauli-\(X\) basis and inform Bob of the outcomes \(m_c,m_d\). Bob corrects again by applying \(Z_b^{m_c\oplus m_d}\). The resulting stator is given by
\begin{equation}
S_{XX}
=\frac1{\sqrt2}\left(
|0\rangle_b\otimes\id_C\id_D
+|1\rangle_b\otimes U_{CD}
\right).
\label{qubit:eq:sxx}
\end{equation}

\subsubsection{\label{qubit:sec:phase-III}Remote Joint Rotation and Readout}

Since \({(U_{CD})}^2=\id_C\id_D\), the stator in Eq.~\eqref{qubit:eq:sxx} gives the following identities:
\begin{equation}
X_bS_{XX}=S_{XX}U_{CD},
\qquad
e^{\ii\theta X_b}S_{XX}
=S_{XX}e^{\ii\theta U_{CD}}.
\label{qubit:eq:stator-relation}
\end{equation}

The identity in Eq.~\eqref{qubit:eq:stator-relation} enables Bob to remotely implement the joint rotation \(e^{\ii\theta U_{CD}}\) by applying \(e^{\ii\theta X_b}\) locally:
\begin{equation}
\begin{aligned}
e^{\ii\theta X_b}S_{XX}
&=S_{XX}e^{\ii\theta U_{CD}}\\
&=\frac1{\sqrt2}\left(
|0\rangle_b\otimes e^{\ii\theta U_{CD}}
+|1\rangle_b\otimes U_{CD}e^{\ii\theta U_{CD}}
\right).
\end{aligned}
\label{qubit:eq:rotated-stator}
\end{equation}
Bob then measures \(b\) in the computational basis and informs Charlie and David of the outcome.

The measurement outcome \(\lvert0\rangle_b\) leaves the target-side operation \(e^{\ii\theta U_{CD}}\) and requires no correction.
Outcome \(\lvert1\rangle_b\) leaves \(U_{CD}e^{\ii\theta U_{CD}}\).
When informed of outcome \(\lvert1\rangle_b\), Charlie and David apply the local corrections \(X_C\) and \(X_D\), respectively.
Their product \(X_CX_D=U_{CD}\) exactly cancels the byproduct and leaves \(e^{\ii\theta U_{CD}}\).

\subsection{\label{qubit:sec:N-receivers}Extension to \(N\) Receivers}
The two-receiver resource of Section~\ref{qubit:sec:two-receiver-protocol} can be extended directly to arbitrary \(N\) for two main reasons. First, all the controlled-\(X\) encoding operators commute with each other, as they are applied to different systems. Second, each branch of the GHZ state shares the same label in the computational basis for all qubits.
We set one of the receivers' qubits at the centre, say \(c_1\), connecting it to all other qubits, including Alice's qubit, Bob's qubit, and all remaining receiver qubits.

\subsubsection{\label{qubit:sec:shared-basis-resource}Resource State and Local Hadamard Gates}

Alice, Bob, and receiver \(j\) hold qubits \(a\), \(b\), and \(c_j\), respectively. Receiver \(j\) also holds target system \(O_j\), where \(j=1,\ldots,N\). One of the receiver qubits, say \(c_1\), is selected as the central qubit for this construction (see Figure~\ref{qubit:fig:N-receiver-topology}(a)).
The initial graph-state resource is

\begin{equation}
\begin{aligned}
|g_{N+2}\rangle
={}&\mathrm{CZ}_{c_1,a}\mathrm{CZ}_{c_1,b}
\prod_{j=2}^{N}\mathrm{CZ}_{c_1,c_j}\\
&\times\left(
|+\rangle_a|+\rangle_b
\bigotimes_{j=1}^{N}|+\rangle_{c_j}
\right).
\end{aligned}
\label{qubit:eq:N-star-direct}
\end{equation}
Following the same process used to obtain the two-receiver GHZ state in Eq.~\eqref{qubit:eq:ghz-form}, Alice applies \(H_a\).
Bob applies \(H_b\), and receivers \(2,\ldots,N\) apply \(H_{c_2},\ldots,H_{c_N}\).
No Hadamard gate is applied to \(c_1\). This gives
\begin{equation}
|\mathrm{GHZ}_{N+2}\rangle
=\frac{|0\cdots0\rangle_{a b c_1\cdots c_N}
      +|1\cdots1\rangle_{a b c_1\cdots c_N}}{\sqrt2}.
\label{qubit:eq:N-GHZ-direct}
\end{equation}
Hence, the resource qubits held by all participants have the same computational-basis value in each branch.

\subsubsection{\label{qubit:sec:local-encoding-stator}Local Encoding and Stator Preparation}

Each receiver \(j\) encodes with a local controlled-\(X_{O_j}\) gate:
\begin{equation}
U_{c_jO_j}
=|0\rangle\!\langle0|_{c_j}\otimes\id_{O_j}
 +|1\rangle\!\langle1|_{c_j}\otimes X_{O_j},
\qquad j=1,\ldots,N .
\label{qubit:eq:N-encoding-direct}
\end{equation}
These encoding operators are applied to different systems, so they can be applied in any order and hence commute with each other.
For the convenience of further discussion below, we define
\begin{equation}
I_N=\bigotimes_{j=1}^{N}\id_{O_j},
\qquad U_N=\bigotimes_{j=1}^{N}X_{O_j}.
\label{qubit:eq:N-operators-direct}
\end{equation}
When the encoding in Eq.~\eqref{qubit:eq:N-encoding-direct} is applied to the GHZ state in Eq.~\eqref{qubit:eq:N-GHZ-direct}, there exist only two branches.
The all-zero branch is encoded with the identity operation.
The all-one branch is encoded with the $U_N$ operation, where each target qubit is encoded with an $X$ gate.
The resulting encoded stator is
\begin{align}
S_{\mathrm{enc}}^{(N)}
=\frac1{\sqrt2}\Bigl(&
|0\rangle_a|0\rangle_b|0\cdots0\rangle_{c_1\cdots c_N}
\otimes I_N
\nonumber\\
&+|1\rangle_a|1\rangle_b|1\cdots1\rangle_{c_1\cdots c_N}
\otimes U_N
\Bigr).
\label{qubit:eq:N-encoded-direct}
\end{align}
Starting from Eq.~\eqref{qubit:eq:N-encoded-direct}, Alice performs the Pauli-\(X\) measurement on \(a\) and reports the outcome to Bob.
Bob corrects with \(Z_b\) when needed (for the \(-\) outcome). This is Alice's authorisation process.
Each receiver then performs the same Pauli-\(X\) measurement on their qubit \(c_j\) and informs Bob of the outcome. Every \(-\) result applies a $-1$ factor to the \(U_N\) term.
Hence, Bob applies a further correction \(Z_b\) if the final equivalent factor on \(U_N\) is $-1$. The resulting stator becomes:
\begin{equation}
S_X^{(N)}
=\frac1{\sqrt2}\left(
|0\rangle_b\otimes I_N+|1\rangle_b\otimes U_N
\right).
\label{qubit:eq:N-stator-direct}
\end{equation}

\subsubsection{\label{qubit:sec:remote-rotation}Remote Rotation}

Just as in Section~\ref{qubit:sec:phase-III},
\(U_N\) defined in Eq.~\eqref{qubit:eq:N-operators-direct} also obeys \(U_N^2=I_N\), since each \(X_{O_j}\) satisfies \(X_{O_j}^2=\id_{O_j}\) and acts on a separate target. Hence, using a derivation similar to that of Eq.~\eqref{qubit:eq:stator-relation}, we obtain:
\begin{equation}
X_bS_X^{(N)}=S_X^{(N)}U_N,
\qquad
e^{\ii\theta X_b}S_X^{(N)}
=S_X^{(N)}e^{\ii\theta U_N}.
\label{qubit:eq:N-stator-relation-direct}
\end{equation}
Bob applies \(e^{\ii\theta X_b}\) to his qubit \(b\) with an arbitrarily chosen \(\theta\).
He measures \(b\) in the computational basis to apply the remote operation.
He informs all receivers of the outcome. Outcome \(|0\rangle_b\) requires no correction.
Receiver \(j\) applies \(X_{O_j}\) as a correction when the reported outcome is \(|1\rangle_b\). The product of these local corrections is \(U_N\), which exactly cancels the byproduct \(U_N\) and leaves the operation:
\begin{equation}
e^{\ii\theta U_N}.
\label{qubit:eq:N-joint-unitary}
\end{equation}
Thus, with Alice's authorisation and the receivers' local corrections, the protocol deterministically implements \(e^{\ii\theta U_N}\) on \(N\) separated target qubits for arbitrary \(N\) and real \(\theta\).
For \(N=2\), it reduces to the two-receiver construction.

\section{\label{qubit:sec:combined-extensions}Unified Qudit Multi-Receiver Construction}
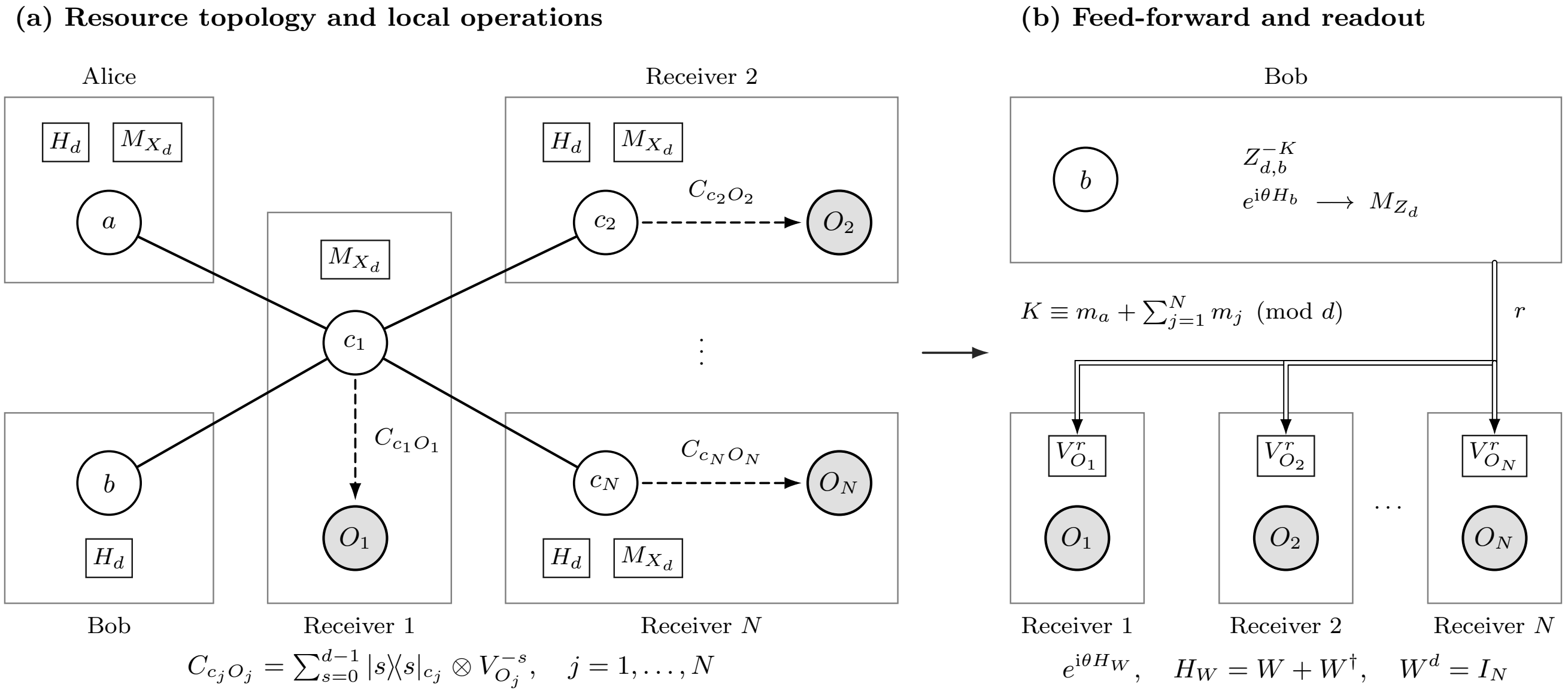
\begin{figure*}[!t]
\centering
\resizebox{0.98\textwidth}{!}{\begin{tikzpicture}[paper,y=1.2cm]
\path[use as bounding box] (-0.2,-2.9) rectangle (18.85,4.12);
\node[heading] at (-0.05,3.88) {(a) Resource topology and local operations};
\node[heading] at (12.0,3.88) {(b) Feed-forward and readout};

\draw[labbox] (-0.05,1.25) rectangle (2.45,3.10);
\node[labname,anchor=south] at (1.20,3.14) {Alice};
\draw[labbox] (-0.05,-1.95) rectangle (2.45,-0.05);
\node[labname,anchor=north] at (1.20,-1.99) {Bob};
\draw[labbox] (3.10,-1.95) rectangle (5.30,1.95);
\node[labname,anchor=north] at (4.20,-1.99) {Receiver 1};
\draw[labbox] (5.95,1.25) rectangle (10.65,3.10);
\node[labname,anchor=south] at (8.30,3.14) {Receiver 2};
\draw[labbox] (5.95,-1.95) rectangle (10.65,-0.05);
\node[labname,anchor=north] at (8.30,-1.99) {Receiver $N$};

\node[anc] (a) at (1.20,1.85) {$a$};
\node[anc] (b) at (1.20,-0.75) {$b$};
\node[anc] (c1) at (4.15,0.65) {$c_1$};
\node[tgt] (o1) at (4.15,-1.30) {$O_1$};
\node[anc] (c2) at (7.15,1.85) {$c_2$};
\node[tgt] (o2) at (9.95,1.85) {$O_2$};
\node[anc] (cn) at (7.15,-0.75) {$c_N$};
\node[tgt] (on) at (9.95,-0.75) {$O_N$};
\draw[edge] (c1)--(a) (c1)--(b) (c1)--(c2) (c1)--(cn);

\node[gatebox] at (0.68,2.65) {$H_d$};
\node[gatebox] at (1.66,2.65) {$M_{X_d}$};
\node[gatebox] at (1.20,-1.50) {$H_d$};
\node[gatebox] at (4.15,1.48) {$M_{X_d}$};
\node[gatebox] at (6.68,2.65) {$H_d$};
\node[gatebox] at (7.66,2.65) {$M_{X_d}$};
\node[gatebox] at (6.68,-1.50) {$H_d$};
\node[gatebox] at (7.66,-1.50) {$M_{X_d}$};

\draw[local] (c1)--node[midway,right=3pt,hint] {$C_{c_1O_1}$} (o1);
\draw[local] (c2)--node[midway,above=3pt,hint] {$C_{c_2O_2}$} (o2);
\draw[local] (cn)--node[midway,above=3pt,hint] {$C_{c_NO_N}$} (on);
\node[hint] at (8.30,0.65) {$\vdots$};

\draw[flowarrow] (10.95,0.55)--(11.75,0.55);

\draw[labbox] (12.00,1.45) rectangle (18.60,3.10);
\node[labname,anchor=south] at (15.30,3.14) {Bob};
\node[anc] (br) at (12.90,2.28) {$b$};
\node[hint,align=left] at (15.85,2.28) {$Z_{d,b}^{-K}$\\[3pt]$e^{\ii\theta H_b}\;\longrightarrow\;M_{Z_d}$};

\node[hint,anchor=west] at (12.00,0.95)
  {$K\equiv m_a+\sum_{j=1}^N m_j\pmod d$};
\draw[ccpath] (17.80,1.45)--(17.80,0.45);
\node[labname,anchor=west] at (17.92,0.95) {$r$};

\draw[labbox] (12.00,-1.95) rectangle (13.60,-0.05);
\node[labname,anchor=north] at (12.80,-1.99) {Receiver 1};
\node[tgt] (out0) at (12.80,-1.30) {$O_1$};
\node[gatebox] (corr0) at (12.80,-0.48) {$V_{O_1}^{r}$};
\draw[cc] (17.80,0.45)--(12.80,0.45)--(corr0.north);

\draw[labbox] (14.50,-1.95) rectangle (16.10,-0.05);
\node[labname,anchor=north] at (15.30,-1.99) {Receiver 2};
\node[tgt] (out1) at (15.30,-1.30) {$O_2$};
\node[gatebox] (corr1) at (15.30,-0.48) {$V_{O_2}^{r}$};
\draw[cc] (17.80,0.45)--(15.30,0.45)--(corr1.north);

\draw[labbox] (17.00,-1.95) rectangle (18.60,-0.05);
\node[labname,anchor=north] at (17.80,-1.99) {Receiver $N$};
\node[tgt] (out2) at (17.80,-1.30) {$O_N$};
\node[gatebox] (corr2) at (17.80,-0.48) {$V_{O_N}^{r}$};
\draw[cc] (17.80,0.45)--(corr2.north);

\node[hint] at (16.55,-1.00) {$\cdots$};
\node[hint,font=\small] at (5.30,-2.60)
  {$C_{c_jO_j}=\sum_{s=0}^{d-1}|s\rangle\!\langle s|_{c_j}\otimes V_{O_j}^{-s},\quad j=1,\ldots,N$};
\node[formula,font=\small] at (15.30,-2.60)
  {$e^{\ii\theta H_W},\quad H_W=W+W^{\dagger},\quad W^d=I_N$};
\end{tikzpicture}}
\caption{\label{qubit:fig:combined-qudit-multireceiver}Qudit extension, shown for $N\geq3$ with intermediate receivers omitted. Panel (a) shows the initial $CZ$ star. The leaf Fourier gates $H_d$ precede the local encodings $C_{c_jO_j}$ and generalised $X$-basis measurements. Alice reports $m_a$ first, followed by the receiver outcomes $m_j$; panel (b) combines Bob's two phase corrections as $Z_{d,b}^{-K}$. Bob then applies $e^{\ii\theta H_b}$, with $H_b=X_{d,b}+X_{d,b}^{\dagger}$, and measures in the computational basis. The gates $H_d$ in (a) are distinct from this Hermitian generator $H_b$. Classical $r$ controls the local corrections, leaving $e^{\ii\theta H_W}$, where $W=\bigotimes_{j=1}^{N}V_{O_j}$.}
\end{figure*}

This section combines the qudit generalisation in Section~\ref{qudit:sec:general-construction} and the multi-receiver construction in Section~\ref{qubit:sec:N-receivers} to give a single-sender, multi-receiver \(d\)-dimensional protocol.
Apart from the dimensional generalisation, we also seek to broaden the class of target operations.
Inspired by the proof of Eq.~\eqref{qudit:eq:stator-period-iff}, we find that the receiver-local operators need not be limited to \(X_{O_j}\). They can first be generalised to unitary operators \(V_{O_j}\) satisfying \(V_{O_j}^{d}=\id_{O_j}\).
In addition, the stator in Eq.~\eqref{qubit:eq:combined-stator} has the same form as that in the single-receiver case, except that the joint target operator replaces the single-target operator.
We will prove that the same necessary-and-sufficient condition can be applied to this joint operator, yielding Eq.~\eqref{qubit:eq:combined-period}.
Hence, we can also prove that the local operation class is broadened even further.
The local operators need only satisfy \(V_{O_j}^{d}=e^{\ii\phi_j}\id_{O_j}\), with \(\sum_{j=1}^{N}\phi_j\equiv0\pmod{2\pi}\), as given in Eq.~\eqref{qubit:eq:combined-local-phases}.
Figure~\ref{qubit:fig:combined-qudit-multireceiver} summarises the resource state, local encodings, and remote operation in this construction.

We keep the construction of the topology of particles as in Section~\ref{qubit:sec:N-receivers}, while extending all resource particles to \(d\) dimensions. The first step is still the application of local Hadamard gates to all qudits except \(c_1\).
We use \(Z_{d,k}|s\rangle_k=\omega^s|s\rangle_k\) for each resource qudit \(k\).
The initial graph state is given by:
\begin{align}
|g_{N+2}^{(d)}\rangle
=\frac1{\sqrt d}\sum_{s=0}^{d-1}
&|s\rangle_{c_1}\otimes Z_{d,a}^{s}|+_d\rangle_a
\otimes Z_{d,b}^{s}|+_d\rangle_b
\nonumber\\
&\otimes\bigotimes_{j=2}^{N}Z_{d,c_j}^{s}|+_d\rangle_{c_j}.
\label{qubit:eq:combined-star-components}
\end{align}
The applied Hadamard gate that maps each factor \(Z_d^s|+_d\rangle\) to \(|s\rangle\) is defined as:
\begin{equation}
H_d|r\rangle=\frac1{\sqrt d}\sum_{t=0}^{d-1}\omega^{-rt}|t\rangle,
\qquad
H_dZ_d^s|+_d\rangle=|s\rangle .
\label{qubit:eq:combined-Hd}
\end{equation}
As a result, all the qudits share the same computational-basis label \(s\) in each branch.
\begin{equation}
|G_{N+2}^{(d)}\rangle
=\frac1{\sqrt d}\sum_{s=0}^{d-1}
|s\rangle_a|s\rangle_b|s\rangle_{c_1}\cdots|s\rangle_{c_N}.
\label{qubit:eq:combined-resource}
\end{equation}

For local encoding, we replace the Pauli-\(X\) operators of Section~\ref{qubit:sec:N-receivers} by fixed unitary operators \(V_{O_j}\).
We initially impose \(V_{O_j}^{d}=\id_{O_j}\), as in Section~\ref{qudit:sec:stator-condition}.
This is sufficient but not necessary for the joint stator relation.
The more general global and local conditions are derived below in Eqs.~\eqref{qubit:eq:combined-period} and \eqref{qubit:eq:combined-local-phases}.

Receiver \(j\) couples \(c_j\) to its target \(O_j\) using the controlled gate
\begin{equation}
C_{c_jO_j}
=\sum_{s=0}^{d-1}|s\rangle\!\langle s|_{c_j}
 \otimes V_{O_j}^{-s}.
\label{qubit:eq:combined-local-gate}
\end{equation}
In each branch of Eq.~\eqref{qubit:eq:combined-resource}, all receiver qudits share the same computational-basis value \(s\).
The local encodings therefore apply the same power \(-s\), giving the joint operator \(\bigotimes_{j=1}^{N}V_{O_j}^{-s}\).

After the local encoding, the stator results in the form
\begin{equation}
\frac1{\sqrt d}\sum_{s=0}^{d-1}
\left(|s\rangle_a|s\rangle_b|s\rangle_{c_1}\cdots|s\rangle_{c_N}\right)
\otimes\left(\bigotimes_{j=1}^{N}V_{O_j}^{-s}\right).
\label{qubit:eq:combined-encoded-stator}
\end{equation}

After the receivers' local encoding process in Eq.~\eqref{qubit:eq:combined-local-gate}, Alice performs the generalised \(X\)-measurement on \(a\). She informs Bob of her outcome \(m_a\). The measurement byproduct is a phase shift of \(\omega^{m_a s}\) on branch \(s\). Bob then corrects by applying \(Z_{d,b}^{-m_a}\) to cancel it out; hence Alice authorises this protocol. Every receiver also measures \(c_j\) in the same generalised \(X\) basis and obtains an outcome \(m_j\).
They also inform Bob of their outcomes.
Bob applies a second correction \(Z_{d,b}^{-(m_1+\cdots+m_N)}\) to cancel out the phase of \(\omega^{(m_1+\cdots+m_N)s}\) due to the receivers' measurements.

After the measurements and Bob's two corrections, the remaining stator is
\begin{equation}
S_N^{(d)}
=\frac1{\sqrt d}\sum_{s=0}^{d-1}|s\rangle_b
\otimes\left(\bigotimes_{j=1}^{N}V_{O_j}^{-s}\right).
\label{qubit:eq:combined-stator-expanded}
\end{equation}

Here we use a method of substitution to simplify the equation and discuss an equivalent global operation. We define
\begin{equation}
W:=\bigotimes_{j=1}^{N}V_{O_j}.
\label{qubit:eq:combined-joint-operator}
\end{equation}
Since all local operators share the same exponent, Eq.~\eqref{qubit:eq:combined-stator-expanded} becomes
\begin{equation}
S_N^{(d)}
=\frac1{\sqrt d}\sum_{s=0}^{d-1}|s\rangle_b\otimes W^{-s}.
\label{qubit:eq:combined-stator}
\end{equation}
Hence, \(W^{-s}\) is an equivalent global operation as it represents the joint action of all receiver-local operators in branch \(s\).

We now relax the sufficient local conditions \(V_{O_j}^{d}=\id_{O_j}\).
To find a necessary and sufficient condition for the joint stator relation, we first examine the global operator \(W\).

Equation~\eqref{qubit:eq:combined-stator} has the same form as \(S_d(V_T)\) in Section~\ref{qudit:sec:stator-condition}, although \(V_T\) is replaced by \(W\). The proof of Eq.~\eqref{qudit:eq:stator-period-iff} does not require the target-side operator to be local and hence is also valid for \(W\).
Applying Eq.~\eqref{qudit:eq:stator-period-iff} to this global relation gives
\begin{equation}
X_{d,b}S_N^{(d)}=S_N^{(d)}W
\quad\Longleftrightarrow\quad
W^d=I_N.
\label{qubit:eq:combined-period}
\end{equation}
Thus we get the necessary and sufficient condition on the global operator: \(W^d=I_N\).

We now express the global constraint in terms of the local operators. In order to determine the equivalent constraint of the joint operation, we use its definition in Eq.~\eqref{qubit:eq:combined-joint-operator}:
\begin{equation}
W^d
=\left(\bigotimes_{j=1}^{N}V_{O_j}\right)^d
=\bigotimes_{j=1}^{N}V_{O_j}^{d}.
\label{qubit:eq:combined-joint-power}
\end{equation}
Therefore, \(W^d=I_N\) can be expressed as:
\begin{equation}
\bigotimes_{j=1}^{N}V_{O_j}^{d}
=\bigotimes_{j=1}^{N}\id_{O_j}.
\label{qubit:eq:combined-tensor-periodicity}
\end{equation}
This implies that the local factors are equal to the corresponding identity operators up to nonzero scalars whose product is one:
\begin{equation}
V_{O_j}^{d}=\gamma_j\id_{O_j},
\qquad
\prod_{j=1}^{N}\gamma_j=1.
\label{qubit:eq:combined-local-scalars}
\end{equation}
Here, \(\gamma_j\) is a scalar, distinct from the receiver-qudit label \(c_j\).
Since \(V_{O_j}\) is unitary, Eq.~\eqref{qubit:eq:combined-local-scalars} requires \(|\gamma_j|=1\).
Writing \(\gamma_j=e^{\ii\phi_j}\) gives
\begin{equation}
V_{O_j}^{d}=e^{\ii\phi_j}\id_{O_j},
\qquad
\sum_{j=1}^{N}\phi_j\equiv0\pmod{2\pi}.
\label{qubit:eq:combined-local-phases}
\end{equation}

Conversely, the local phase relations in Eq.~\eqref{qubit:eq:combined-local-phases} imply \(W^d=I_N\).
These relations are therefore equivalent to the global condition and are necessary and sufficient for the joint stator eigenoperator relation.
The individual operators need not satisfy \(V_{O_j}^{d}=\id_{O_j}\).
Non-trivial local phases are allowed, provided that they cancel exactly in the tensor product.

According to the result of Section~\ref{qudit:sec:stator-condition}, under the local periodicity condition \(V_{O_j}^d=\id_{O_j}\), each receiver has a maximum of \(d^2-d\) continuous degrees of freedom when choosing the encoding operator.
Since each receiver could independently choose their own encoding operator, for \(N\) different receivers, the maximum number of continuous degrees of freedom is
\[
N(d^2-d).
\]

In our further extension, we can relax the above condition so that each receiver could additionally choose a continuous phase parameter, as long as they meet the global constraint, which is given by
\[
\sum_{j=1}^{N}\phi_j\equiv0\pmod{2\pi}.
\]
Only \(N-1\) of these phase parameters are independent.
Hence, the maximum number of continuous degrees of freedom for all receivers when choosing their respective local encoding operators is given by
\[
N(d^2-d)+N-1.
\]
Hence, for the same number of receivers, further relaxing the local periodicity condition provides the receivers with \(N-1\) additional continuous degrees of freedom when choosing their local encoding operators.

With the same expansion technique, the eigenoperator relation in Eq.~\eqref{qubit:eq:combined-period} can be extended to a relation for analytic functions, just as in Section~\ref{qudit:sec:stator-condition}:
\begin{equation}
f(X_{d,b})S_N^{(d)}=S_N^{(d)}f(W).
\label{qubit:eq:combined-function-relation}
\end{equation}
This is an algebraic mapping for analytic \(f\).
For deterministic remote implementation of \(f(W)\), Bob's operation \(f(X_{d,b})\) must be unitary.
Bob first applies \(f(X_{d,b})\).
Under this condition, Bob's computational-basis measurement with outcome \(r\) leaves the target-side operator \(W^{-r}f(W)\).
The receivers' local corrections \(V_{O_j}^{r}\) have product \(W^r\), leaving \(f(W)\).

Following Section~\ref{qudit:sec:operation-readout}, we also construct a continuous joint operation. We define similar Hermitian generators, simply replacing the target-side \(X_T\) operator with the global joint operation \(W\):
\[
\begin{aligned}
H_b&=X_{d,b}+X_{d,b}^{\dagger},\\
H_W&=W+W^{\dagger}.
\end{aligned}
\]
Here, \(X_{d,b}^{\dagger}=X_{d,b}^{d-1}\) and \(W^{\dagger}=W^{d-1}\), since both operators are unitary and their \(d\)th powers are the identity.
Equation~\eqref{qubit:eq:combined-function-relation} suggests that:
\[
\begin{aligned}
H_bS_N^{(d)}&=S_N^{(d)}H_W,\\
e^{\ii\theta H_b}S_N^{(d)}&=S_N^{(d)}e^{\ii\theta H_W},
\qquad \theta\in\mathbb R.
\end{aligned}
\]

Bob applies \(e^{\ii\theta H_b}\) to his qudit \(b\).
He then measures \(b\) in the computational basis and informs all receivers of the outcome \(r\).
Using Eq.~\eqref{qubit:eq:combined-stator}, Bob's rotation gives
\[
\begin{aligned}
e^{\ii\theta H_b}S_N^{(d)}
&=S_N^{(d)}e^{\ii\theta H_W}\\
&=\frac1{\sqrt d}\sum_{s=0}^{d-1}|s\rangle_b
\otimes W^{-s}e^{\ii\theta H_W}.
\end{aligned}
\]
The projection for outcome \(r\) acts as a Kronecker delta, selecting \(s=r\) and leaving the target-side operator \(W^{-r}e^{\ii\theta H_W}\).
Receiver \(j\) then corrects with \(V_{O_j}^{r}\). The tensor product of the receivers' corrections cancels out \(W^{-r}\):
\[
\begin{aligned}
\bigotimes_{j=1}^{N}V_{O_j}^{r}&=W^r,\\
W^r\left(W^{-r}e^{\ii\theta H_W}\right)&=e^{\ii\theta H_W}.
\end{aligned}
\]
The remaining operation is the desired joint rotation \(e^{\ii\theta H_W}\).

As in Section~\ref{qudit:sec:operation-readout}, to be valid, the operation has to be unitary. The Hermitian construction of \(H_b\) and \(H_W\) ensures the unitarity of \(e^{\ii\theta H_b}\) and \(e^{\ii\theta H_W}\) for arbitrary real \(\theta\). Hence, we succeed in constructing the remote joint operation for the \(d\)-dimensional one-sender multi-receiver protocol.

\section{\label{sec:practice}Experimental Feasibility}
Recently, photonic platforms have extended multipartite GHZ states beyond qubit systems. A three-ququart GHZ state was prepared in a recent silicon-photonic experiment, which corresponds to our resource in the \(d=4, N=1\) case. It also implemented the four-dimensional generalised CNOT gate (\(C_4X_4\)), which is used in our \(d=4\) encoding process~\cite{chiQuditGreenbergerHorne2026}.

To demonstrate the feasibility of remote entanglement between higher-dimensional (\(d=4\)) systems, which is required in our high-dimensional remote protocol, a recent experiment has generated Bell states in two-level subspaces of two separated atomic qudits using time-bin-encoded photons~\cite{shalaevPhotonicNetworkingQuantum2026}.

The Pauli-X gate and Hadamard gate on a single qutrit have already been experimentally implemented on a superconducting transmon. These correspond to the generalised Pauli-X gate and the inverse of the Hadamard gate required in our \(d=3\) protocol~\cite{yuEfficientImplementationSingleQutrit2026}.

Arbitrary single-qudit unitary operations have already been realised in physical pulses on a superconducting transmon with up to eight levels, and such local unitary operations are required in our high-dimensional protocol~\cite{championEfficientControlTransmon2025}.

There is also an experiment that implements a non-local gate with deterministic logic, single-shot readout, and real-time feed-forward without post-selection. This can be seen as a practical proof-of-concept experiment for LOCC-based remote operations. This experiment implements a remote CNOT gate and is based on carbon-13 nuclear spins and NV electron spins~\cite{iulianoUnconditionallyTeleportedQuantum2026}.

\section{\label{sec:conclusion}Conclusion}

This work has generalised the one-sender case of graph-state controlled remote implementation of operations from qubits to qudits of arbitrary dimension and from a single receiver to multiple receivers.
The dimensional extension broadens the choice of target-side encoding operators beyond the Pauli-\(X\) shift while keeping the sender-side operation and the stator form unchanged.
For a general unitary operation \(V_T\) on the target system, the stator eigenoperator relation holds if and only if
\[
V_T^d=I_T.
\]
For the multi-receiver qubit extension, the receiver-local target operations are determined simultaneously by the same ancilla value. These operations therefore form the joint operator \(U_N\) and the corresponding remote joint rotation \(e^{\ii\theta U_N}\).
\[
U_N=\bigotimes_{j=1}^{N}X_{O_j}.
\]

The final stator of the multi-receiver construction has the same form as that of the single-receiver construction. The dimensional extension can therefore be directly applied to the multi-receiver case.
Hence, the same condition for the stator relation can be applied to the joint target operation in the multi-receiver extension.
\[
W=\bigotimes_{j=1}^{N}V_{O_j},
\qquad
W^d=I_N.
\]
Compared with the single-receiver case, the condition is broadened so that each receiver's local operation can equal the identity up to a phase after being applied \(d\) times. These phases must cancel exactly in the tensor product describing the joint operation.
\[
V_{O_j}^{d}=e^{\ii\phi_j}\id_{O_j},
\qquad
\sum_{j=1}^{N}\phi_j\equiv0\pmod{2\pi}.
\]
For analytic \(f\), the stator gives the algebraic mapping \(f(X_{d,b})S_N^{(d)}=S_N^{(d)}f(W)\).
The protocol deterministically implements \(f(W)\) when Bob's operation \(f(X_{d,b})\) is unitary.

The present results focus on these extensions within the graph-state stator construction considered above.
A natural direction for future work is to further generalise the one-sender-to-\(N\)-receiver protocol to \(N\)-sender-to-\(M\)-receiver networks, or to investigate different stator constructions supporting other operation classes.

\section*{AI Use Disclosure}

The ideas, protocol constructions, proofs, and manuscript text in this work were conceived, derived, and written by the authors. GPT-5.6 Sol was used under the authors' direction solely to assist with LaTeX typesetting, drafting and debugging TikZ code for author-designed illustrative diagrams, and reviewing the authors' text for grammar and clarity. All resulting figures, formatting, and author-implemented revisions were manually verified by the authors, who take full responsibility for all content.

\bibliography{bib}
\end{document}